\documentclass[twocolumn,aps,prl,10pt]{revtex4-1}
\usepackage{graphicx}
\usepackage{amssymb,amsmath,bm}
\usepackage{footnote}
\usepackage[colorlinks, linkcolor=blue,anchorcolor=blue,citecolor=blue,urlcolor=blue]{hyperref}

\usepackage{amsmath}
\usepackage{fancyhdr}
\usepackage{bm}
\usepackage{xcolor}
\usepackage{isomath}
\usepackage{booktabs}
\usepackage{graphicx}

\begin{document}

\title{Gravitational angular response of a spin and topological matter through quantum optics and the magnetic field}

\author{Han Zhao and Karyn Le Hur}
\affiliation{$^1$CPHT, CNRS, Ecole Polytechnique, Institut Polytechnique de Paris, Route de Saclay, 91128 Palaiseau, France} 
\date{\today}

\begin{abstract}
A topological spin-1/2 can be realized in engineered quantum circuits through a radial magnetic field in correspondence with topological materials. We introduce a coupling to a cavity adding then quantum fluctuations effects in the longitudinal component of the magnetic field. We introduce relations showing why the result of those quantum fluctuations is topological and measurable through the induction of a radiative field in a resonant cavity when driving the spin state from north to south 
on the Bloch sphere and when applying an electric field on the lattice to measure the quantum Hall response.  We find an interesting topological gravitational response in particular in the strong light-matter coupling limit linked to the cavity dynamics. 
The methodology can be applied to a spin array through applications in quantum energy, magneto-optic and magneto-electric relations. 
\end{abstract}

\maketitle

The quantum Hall effect is a topological state of matter which is insulating in the bulk and shows an additional flow of current at the edges \cite{QHE}. Yet, it reveals an interesting
quantized Hall transversal conductivity \cite{TKNN}. The analogy with the Dirac oscillator in quantum mechanics is an important step to reveal the Landau levels \cite{Mark} and quantum geometry \cite{Haldane}. In graphene, the quantum Hall physics also leads to a pseudo-spin describing the two sublattices of the honeycomb lattice interacting with the Dirac oscillator representing then the quantized vector potential in the plane of the material \cite{Mark}. The quantum Hall response is then invariant in the presence of the harmonic oscillator which can also describe a cavity \cite{Stockholm}. This work then aims to question if the topological response is also readable in the cavity \cite{ReviewAcademie}. Our quest is also associated from a general sense to topologically protected photo-electric and photo-magnetic effects. As a specific application, we have shown that the topological invariant is measurable from a local cavity coupled to a Haldane honeycomb light system through the reflexion coefficient \cite{JulianKaryn}.  A similar protocol allows for the measure of the Zak phase or invariant for one-dimensional topological lattice models \cite{SSHTal,Boulder}. To illustrate our quest, we begin with the topological spin-$\frac{1}{2}$ which is engineered through a radial magnetic field describing the physics of topological lattice models and topological band structures \cite{KarynReview}. This view is particularly appropriate to introduce protocols to measure topological invariants \cite{google,Boulder2}. A similar superconducting system allows for the measure of the quantum metric \cite{Tan}. Driving the spin from north to south pole allows for the measure of the local Berry curvature \cite{Berry} and of the global topological invariant \cite{google,Boulder2} associated to the topological Haldane honeycomb lattice model \cite{Haldanehoneycomb} and the quantized Hall transversal conductivity \cite{KarynReview}. In recent works, we have introduced the quantum dynamo effect resulting from the coupling between such a topological spin-$\frac{1}{2}$ system and a cavity \cite{dynamo1,dynamo2}. For those applications, cavity also designates a circuit quantum electrodynamics architecture i.e. a microwave cavity. The relation between the induced response in the cavity and topological properties of the driven spin system remains to be globally understood \cite{dynamo2}.
 
In this Letter, we derive general and simple relations between the coupling with the cavity, the properties of the topological spin-$\frac{1}{2}$ and of the topological matter. The cavity will allow for the measure of the topological invariant and of topological phase transitions from the induced radiative field which also corresponds to the induction of a time-dependent correction to the applied longitudinal magnetic field. We find an interesting topological gravitational response when increasing the coupling with the cavity while preserving the quantized transversal angular momentum (current). This work also addresses quantum energetics applications through a resonant cavity. We address the role of interactions between spins and we discuss the cavity-frequency softening effects through a self-consistent theory of the cavity field. We show how the methodology can be applied on a lattice via a local coupling with a cavity in relation with a topological material such as a Haldane model with a charge density wave substrate
producing an alternating potential \cite{Haldanehoneycomb}. 

The dynamo effect describes a topological spin-$\frac{1}{2}$ coupled to a cavity through the Hamiltonian \cite{dynamo1,dynamo2}
\begin{equation}
H = -{\bf d}\cdot \mathbfit{\sigma} -M\sigma_z +\lambda(a+a^{\dagger})\sigma_z + \hbar\omega a^{\dagger} a,
\end{equation}
where we introduce the Pauli matrices $\mathbfit{\sigma}$ with eigenvalues $\pm$ and ${\bf d} = (d\cos\varphi\sin\theta,d\sin\varphi\sin\theta,d\cos\theta)$.
Here, $\theta$ and $\varphi$ correspond to the polar and azimuthal angles respectively in spherical coordinates, the ${\bf d}$ vector corresponds to the application of a radial magnetic field and $M$ is an applied longitudinal field that will drive a topological phase transition. Below, we introduce the radiative field as the (dimensionless) response $\langle a(t) + a^{\dagger}(t)\rangle = h_{ind}(t)$ from Heisenberg equations of motion \cite{dynamo2,KarynReview}
\begin{eqnarray}
\label{topofield}
h_{ind}(t) = -\frac{2\lambda}{\hbar}\int_0^{t} dt' \sin(\omega(t-t')) \langle \sigma_z(t')\rangle.
\end{eqnarray}
We suppose an initially empty cavity $\langle a(0)\rangle=\langle a^{\dagger}(0)\rangle$. The coupling with the cavity will modify the energetics and this will also provide a quantum character to the longitudinal magnetic field which is proportional to $B_M(t)=M-\lambda(a(t)+a^{\dagger}(t))$. For weak-coupling and adiabatic driving, from Ehrenfest theorem e.g. at $\varphi=0$
\begin{eqnarray}
\langle \sigma_z\rangle &=& \cos\tilde{\theta}=\frac{d\cos\theta+M}{\sqrt{d^2+M^2+2dM\cos\theta}} \\ \nonumber
\langle \sigma_x\rangle &=& \sin\tilde{\theta}=\frac{d\sin\theta}{\sqrt{d^2+M^2+2dM\cos\theta}}.
\end{eqnarray}
For a spin-$\frac{1}{2}$ the integral of the Berry curvature on the unit sphere, i.e. the topological invariant \cite{Berry}, can be equivalently measured through the spin responses at the poles \cite{KarynAndrea}
\begin{eqnarray}
\label{toponumber}
C &=& \frac{1}{2}\left(\langle \sigma_z(\tilde{\theta}(\theta=0))\rangle - \langle \sigma_z(\tilde{\theta}(\theta=\pi))\rangle\right) \\ \nonumber
&=& \frac{1}{2}\left( \hbox{sgn}(d+M) + \hbox{sgn}(d-M)\right).
\end{eqnarray}
It reveals a topological phase transition when $d=\pm M$. If we drive the spin state (adiabatically) from north to south pole adjusting $\theta=vt$ in time then the final time is introduced such that $vT=\pi$. 
The topological phase transition can also be probed through the spin responses. 

\begin{figure}[t]
\hskip 2cm \includegraphics[width=8cm]{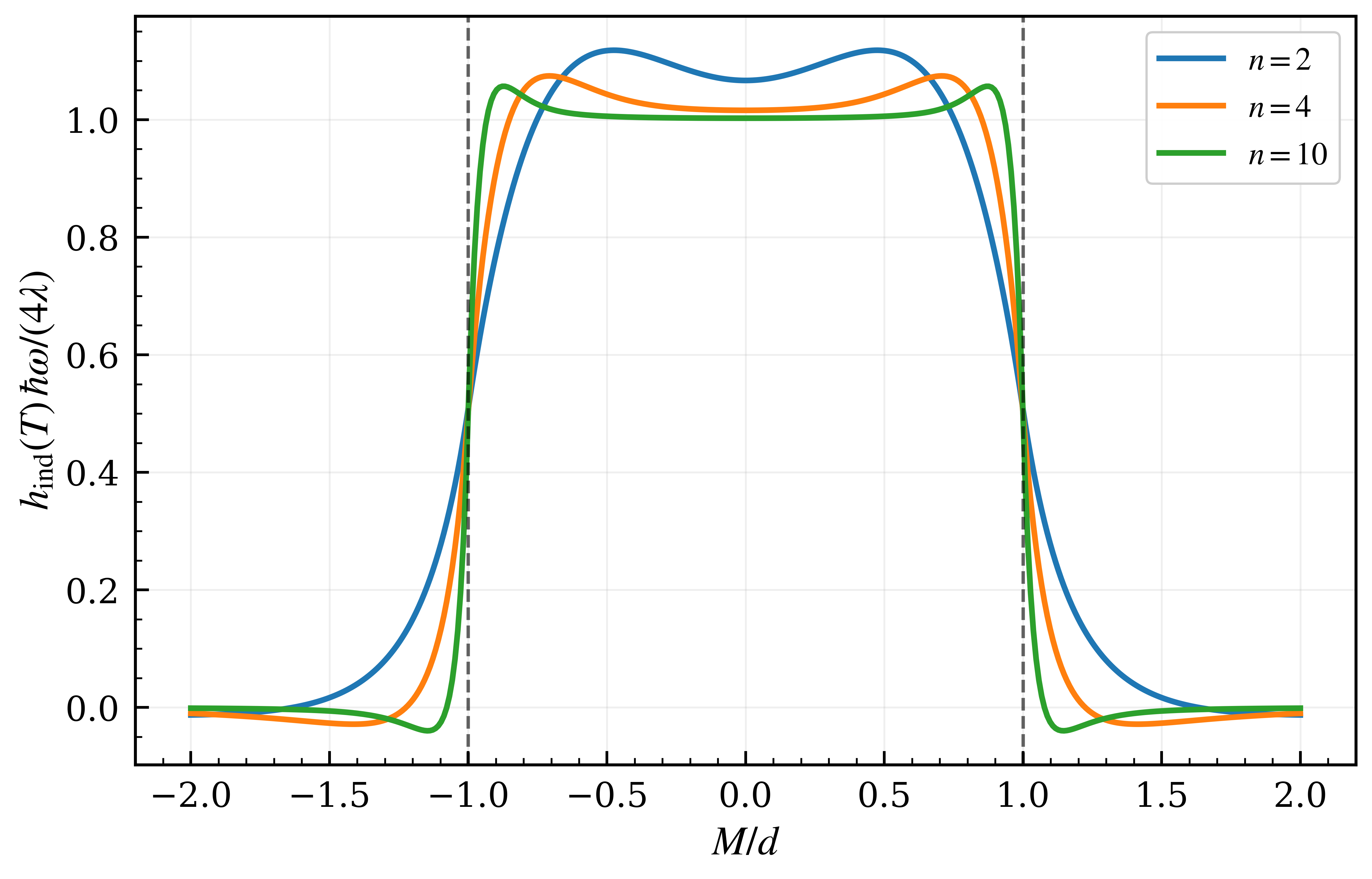}
\caption{Induced dynamo field factor $h_{ind}(T)\hbar\omega/(4\lambda)=C$ with a time integration $T$ of 3000 points obtained with the adiabatic spin polarization and Eq. (\ref{topofield}). The parameters are such that $d=1$, $v=0.1$, $\lambda=1$, $\hbar=1$, $T=\frac{\pi}{v}=10\pi$ with $\omega=2nv$ and $n=2,4,10$ i.e. $\omega=0.4,0.8,2$. For the horizontal axis, $M/d\in[-2,2]$ with 400 sampling points. The same figure is reproduced with a numerical time-evolution of the cavity wavefunction.}
\label{figure1}
\end{figure}

Here, we describe the quantum fluctuations effect in the magnetic field through the dynamo effect and $B_M(t)$ starting first from the weak-coupling limit.
We fix the driving time such that we reach the topological resonant situation introduced as $\omega T=2n \pi$, with $n\in \mathbb{N}$, where $T$ is the time to `drive' effectively the spin state from north to south pole adiabatically i.e. with 
$\langle \sigma_z(t)\rangle = \cos \tilde{\theta}(\theta=vt)$ and with $\frac{d}{dt}\langle \sigma_z(t)\rangle \rightarrow 0+{\cal O}(v)$. Then, from partial integration, we can write Eq. (\ref{topofield}) through Eq. (\ref{toponumber}) as
\begin{eqnarray}
\label{dynamo}
\frac{\hbar\omega}{4\lambda}h_{ind}(T) = \frac{1}{2}\left(\cos(\omega T)\langle \sigma_z(0)\rangle - \langle \sigma_z(T)\rangle\right)=C.
\end{eqnarray}
We must then satisfy $\omega=2nv$ with $n\in \mathbb{N}$. If we imagine a microwave cavity such that $f=\frac{\omega}{2\pi}\sim 1 GHZ$ and a sweep time $T\sim 1\mu s$ then this would lead to $n\sim 10^3$. As a first important step, then we verify numerically that the formulae in Eqs. (\ref{toponumber}) and (\ref{dynamo}) indeed reveal the topological phase transition of the spin-$\frac{1}{2}$; see Fig. \ref{figure1} which already corresponds to a quite significant light-matter coupling that we will address below. The derivative of the induced field at the transition verifies
\begin{equation}
\left| \frac{\partial h_{ind}(T)}{\partial M}\right| \sim \frac{4n\pi \lambda}{\hbar M v}.
\end{equation}
For reasonable values of $n\sim 10$ it reveals a clear jump at the topological phase transition within the adiabatic limit. 
In the closed cavity-system, the dynamics is unitary. There is then a coherent conversion of the work from the driving system onto spin and cavity energy \cite{KarynReview}. The energy stored in the cavity can be characterized through photon occupation
(quantum heat). In the weak-adiabatic limit we also find $\hbar\omega\langle a^{\dagger} a\rangle \approx \frac{4\lambda^2}{\hbar\omega}$. The quantum dynamo effect then produces energy through quantum heat. In Ref. \cite{dynamo2}, we have introduced a slightly different version of the dynamo efficiency through the dynamo energy $\Delta E_{dyn}$. We underline here the recent interest in quantum heat and quantum thermodynamics \cite{heat1,heat2,heat3} such that this work may also find practical applications. From a rotating frame analysis \cite{dynamo2}, we find that as long as $v\ll d$ then the spin response and therefore $h_{ind}(T)$ are multiplied by the prefactor $d^2/\Omega^2$, with $\Omega=\sqrt{d^2+v^2}$, if we keep the definitions of spin eigenvalues to $\pm 1$. When increasing $v$ further, the dynamo effect is progressively hidden through fast fluctuations in time. 

\begin{figure}[t]
\hskip 2cm \includegraphics[width=8cm]{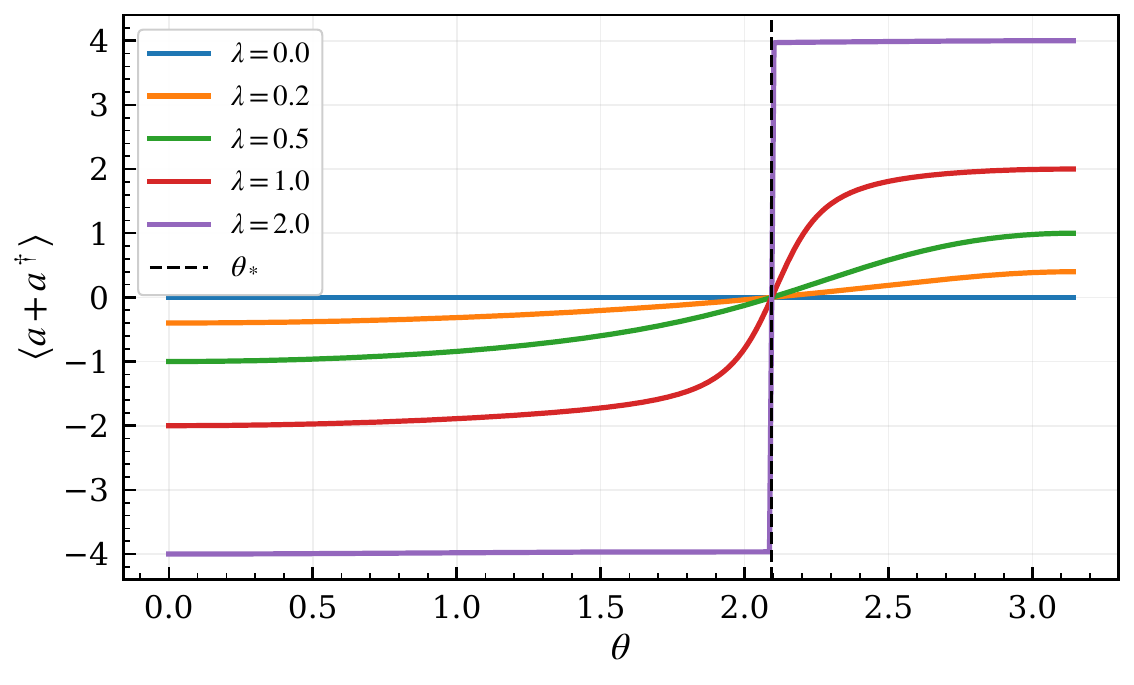}
\caption{Dynamo response $\langle a+a^{\dagger}\rangle$ as a function of polar angle $\theta\in [0;\pi]$ (400 sampling points) for $d=1$, $M=0.5$, $\omega=1$, $\hbar=1$ such that
$\theta^* = \arccos(-\frac{M}{d})=\frac{2\pi}{3}$. The spin-cavity coupling reads $\lambda=0, 0.2, 0.5, 1, 2$ with a photons-number cutoff $n_{max}=40$. At $\lambda=2$, this illustrates the strong-coupling behavior of Eq. (\ref{spintopo}) as a result of the quantum stochastic fluctuations in the azimuthal angle resulting in $\tilde{d}_x=\tilde{d}_y\rightarrow 0$.}
\label{figure2}
\end{figure}

To study the response beyond weak-coupling, we apply a spin rotation $U=e^{g \sigma_z(a^{\dagger}-a)}$ valid for any coupling $\lambda$ with $g=\frac{\lambda}{\hbar\omega}$. This results in the rotated Hamiltonian
\begin{eqnarray}
\label{rotatedH}
\tilde{H} &=& \hbar\omega a^{\dagger} a - \frac{\lambda^2}{\hbar\omega} - (d\cos\theta+M)\sigma_z \\ \nonumber
&-& d\sin\theta \left(\sigma^+ e^{-i\varphi} e^{2g(a^{\dagger}-a)} + \sigma^- e^{i\varphi} e^{-2g(a^{\dagger}-a)}\right).
\end{eqnarray}
The rotation then produces quantum stochastic fluctuations in the determination of the azimuthal angle which can also be interpreted as a decoherence factor. Projecting onto the oscillator vacuum state
$\langle 0| e^{\pm 2g(a^{\dagger}-a)}|0\rangle=e^{-2g^2}$ this is equivalent to produce a deformation of the ${\bf d}$-vector as $\tilde{{\bf d}}$ such that $\tilde{d}_z(\theta)=d\cos\theta+M$,
$\tilde{d}_x(\theta,g)=d\sin\theta\cos\varphi e^{-2g^2}$ and $\tilde{d}_y(\theta,g)=d\sin\theta\sin\varphi e^{-2g^2}$ with the norm $\tilde{d}_{eff} = \sqrt{(d\cos\theta+M)^2 +e^{-4g^2} d^2\sin^2\theta}$. Then, the topological invariant $C$ remains identical for any value of $\lambda$. A simple physical justification is to say that at the poles $\tilde{d}_x=\tilde{d}_y=0$ such that Eq. (\ref{toponumber}) remains the same. We can verify this result evaluating the Berry gauge potential $A_{\varphi}=-i\langle \psi|\partial_{\varphi}|\psi\rangle$ for the lowest-energy eigenstate of the spin-$\frac{1}{2}$ such that the topological invariant also reads
\begin{eqnarray}
C &=& \frac{1}{2\pi}\int_0^{2\pi} d\varphi \int_{\tilde{\theta}(\theta=0)}^{\tilde{\theta}(\theta=\pi)} \partial_{\tilde{\theta}} A_{\varphi} d\tilde{\theta} \\ \nonumber
&=& \frac{1}{2}\left(\hbox{sgn}(\tilde{d}_z(0)) - \hbox{sgn}(\tilde{d}_z(\pi))\right).
\end{eqnarray}
This is then equivalent to the result of Eq. (\ref{toponumber}) at any $\lambda$. It is important to emphasize that the topological invariant is equivalently written in spherical coordinates or similarly as in an effective flat space as above \cite{KarynReview,google}. In this way, the topological invariant is preserved when increasing the light-matter interaction. In the limit $g\rightarrow +\infty$, interestingly we also identify $\langle \sigma_z\rangle = \hbox{sgn}(d\cos\theta+M)$. Introducing the angle $\theta_*$ such that $d\cos\theta_*+M=0$, we verify numerically this strong-coupling response 
\begin{eqnarray}
\label{spintopo}
\langle \sigma_z(\theta<\theta_*)\rangle_{g\rightarrow +\infty} &=& \langle \sigma_z(0)\rangle_{g=0} \\ \nonumber
\langle \sigma_z(\theta>\theta_*)\rangle_{g\rightarrow +\infty} &=& \langle \sigma_z(\pi)\rangle_{g=0} 
\end{eqnarray}
such that the dynamo response in Fig. \ref{figure2} also follows this spin behavior. This formula can also be interpreted as a Dirac string effect, as follows. From our method \cite{KarynReview}, the magnetic topological charge in the core of the unit sphere associated to the parameter space representing the direction of the magnetic field is revealed from each pole. The physics in Eq. (\ref{spintopo}) is similar as if we transport the information of each pole onto the equatorial plane in a thin cylinder (handle) for the two regions $\theta<\theta_*$ and $\theta>\theta_*$ with $\theta_*\sim \frac{\pi}{2}$ when $M\ll d$. Interestingly, we verify in Fig. \ref{figure2} that at strong-coupling the plateaus in the induced field yet follow a similar equation as Eq. (\ref{dynamo})
which can be then understood as a signature of the stability of the topological invariant even at strong-coupling: $h_{ind}(T)-h_{ind}(0)=\frac{4\lambda}{\hbar\omega}C$. In the Supplementary Material \cite{SM}, we show that at strong-coupling the potential in the cavity also reveals two minimas $\pm h_{ind}$ when $\theta\rightarrow\theta_*$.

The gravitational response can be first substantiated through the induced curvatures in a general sense and also through the quantum metric \cite{Tan} revealing how two points which are close on the surface can produce a different quantum response through the form of the eigenstates. For fixed $g$, for the lowest-energy eigenstate of the model associated to $\tilde{H}$ we find the relation 
\begin{equation}
|\langle \psi(\theta,\varphi)|\psi(\theta,\varphi')\rangle|^2 = \alpha+\beta \cos(\varphi'-\varphi),
\end{equation}
with $\alpha = \frac{1}{2}\left(1+\frac{\tilde{d}_z^2}{\tilde{d}_{eff}^2}\right)$ and $\beta=\frac{1}{2}\left(1-\frac{\tilde{d}_z^2}{\tilde{d}_{eff}^2}\right)$. The function $\alpha$ is also related to the response to a classically circularly light field producing a topological quantization of this response at the two poles \cite{KarynReview,KarynAndrea,global} and when $g\rightarrow +\infty$ we identify $\alpha=1$ for any $\theta$. For a small angle difference $\varphi'=\varphi+\delta\varphi$ 
such that $1-|\langle \psi(\theta,\varphi)|\psi(\varphi',\theta)\rangle|^2 = \frac{\beta}{2}(d\varphi)^2=g_{\varphi\varphi} (d\varphi)^2$ then this results in the quantum metric 
\begin{equation}
g_{\varphi\varphi} = \frac{1}{4}\left(1-\frac{\tilde{d}_z^2}{\tilde{d}_{eff}^2}\right).
\end{equation}
When $g\rightarrow +\infty$, we find that $g_{\varphi\varphi}\propto e^{-4g^2}$. This is as if we would approach 
the topological (magnetic) charge very closely in the core. When $g=0$ and $M=0$ $g_{\varphi\varphi}$ would measure the square of the Berry curvature \cite{Tan}. 

The question is then: why is the induced radiation field at time $T$ related to topological properties of the matter.
To elucidate this question we study the effect of the induced field $h_{ind}(t)$, which is modulated in time, onto the Maxwell-Faraday's equation with ${\cal B}_M(t)=\langle B_M(t)\rangle$. 
Since the induced field is along $z$ direction we can equivalently work in cylindrical coordinates. We have a precise map for topological properties
from the sphere to the cylinder geometry including the quantum Hall response \cite{KarynReview}. From energy dimension, $\mu\cdot {\cal B}_M(t)=-\lambda h_{ind}(t)$. 
Since we have doubled the eigenvalues of the spin to $\pm 1$ (in units of $\hbar=1$) the magnetic moment reads $\mu\approx -g_s \mu_B S \rightarrow -\frac{e}{m_e}$ with $m_e$ the electron mass in this correspondence.
Fixing $\hbar=1$ also allows us to mix the classical physics with quantum physics below. Therefore, from $\mathbb{\nabla}\times {\bf E} = -\frac{\partial {\cal B}_M(t)}{\partial t}{\bf e}_z$ this produces an electric field along the angle $\varphi$ which is common to spherical and cylindrical coordinates, $\mathbb{\nabla}\times {\bf E} = \frac{1}{r}\frac{\partial}{\partial r}(r E_{\varphi}){\bf e}_z = \frac{E_{\varphi}}{r}{\bf e}_z$. On this surface, the magnetic charge density 
$\rho_m$ and the magnetic current density $\rho_m$ are zero. From the Newton equation for a charge $e$ and from the force $e\frac{E_{\varphi}}{r}$ along the azimuthal angle, for a unit radius $r=1$ associated to the surface of the cylinder 
this results in $|J_{\varphi}| =e v_{\varphi} = \lambda h_{ind}(t) e$. Driving the spin state along the polar angle in spherical coordinates is equivalent to a gravitational view where an electron (with the same spin-$\frac{1}{2}$) would navigate from north to south pole as a result of an additional longitudinal electric field. As a result of the topological spin physics and of the radial magnetic field, this generally induces a topological angular current $|J_{\varphi}|$ which is proportional to the topological invariant $C$ \cite{KarynReview}. Since $J_{\varphi}$ is related to $h_{ind}$ from equations above this justifies why $h_{ind}$ is topologically protected. 
At resonance, we also have $v_{\varphi}=\frac{2\pi}{{\cal T}}$ with ${\cal T}$ the time period associated to the perimeter $2\pi r=2\pi$. If we assume that ${\cal T}$ is of the same order as the time $T$ introduced earlier and that $h_{ind}({\cal T})\sim h_{ind}(T)$ in Eq. (\ref{dynamo}), then this would correspond to fix a light-matter coupling $\lambda^2\sim \frac{v\omega}{2}$.

\begin{figure}[t]
\hskip 2cm \includegraphics[width=8cm]{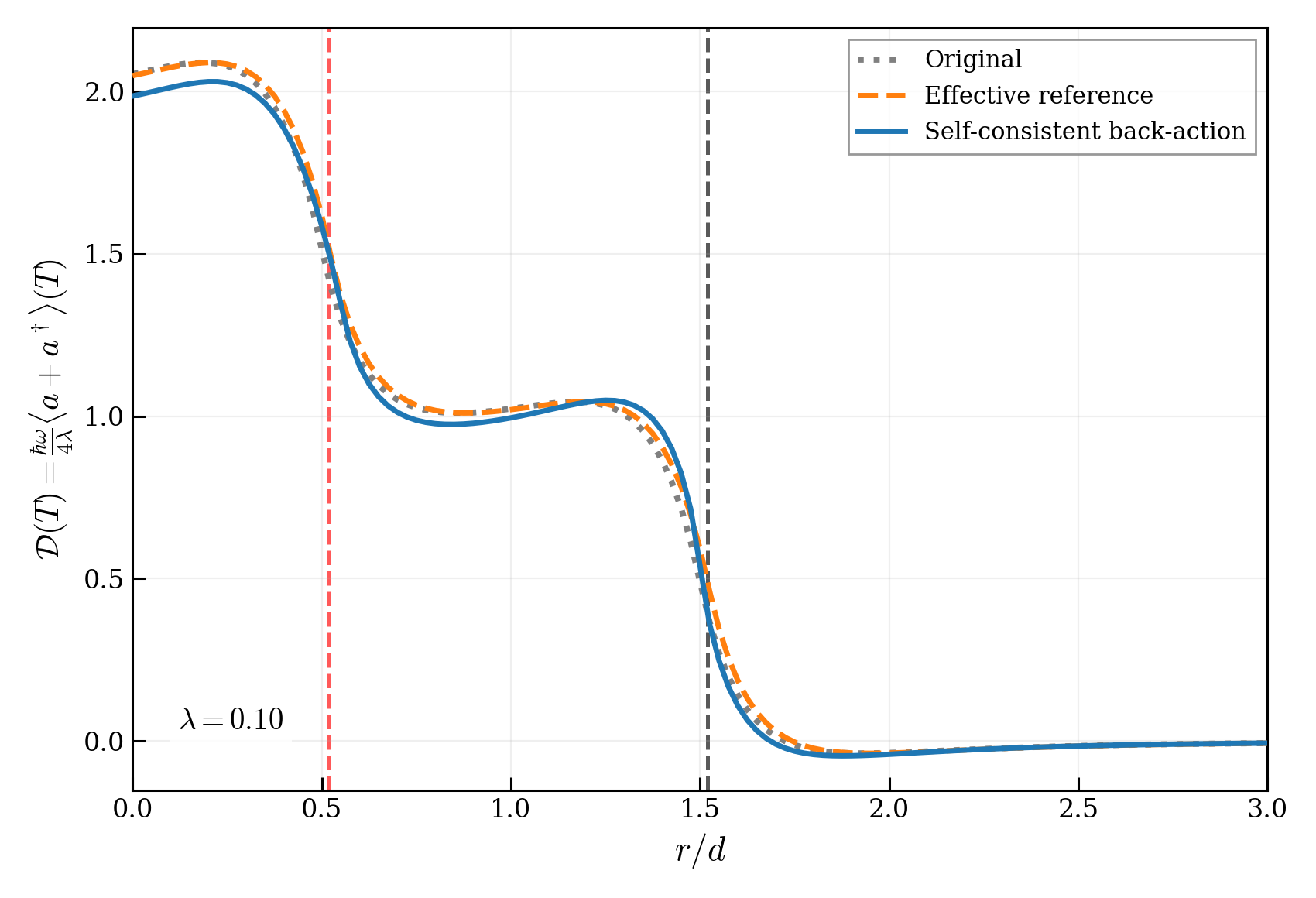}
\caption{Dynamo response ${\cal D}(T)=\frac{\hbar\omega}{4\lambda}h_{ind}(T)= C$ is shown as a function of the bare Ising interaction $r/d$ with $r=r_z$ for cavity-spin coupling $\lambda=0.1$. The gray dotted line corresponds to the original adiabatic spin-source model without cavity back-action. The orange dashed-curve corresponds to the effective-interaction prediction with
$r_{eff}=r-\frac{2\lambda^2}{\hbar\omega}$ \cite{SM}. The blue solid curve show the self-consistent adiabatic spin-cavity response including cavity back-action \cite{SM}. The red and black vertical dashed lines indicate the positions of the topological phase transitions at $r_{c1}=d-M+\frac{2\lambda^2}{\hbar\omega}$ and $r_{c2}=d+M+\frac{2\lambda^2}{\hbar\omega}$. Parameters are $d=1$, $M=M_1=M_2=0.5$, $\omega=1$, $v=0.1$ and $\hbar=1$.}
\label{figure3}
\end{figure}

 If we drive a general ensemble of $N$ spins on the sphere, we can generalize simply the results above introducing the total pseudo-spin response $\sum_{i=1}^N \langle\sigma_i^z(t)\rangle$  in Eq. (\ref{topofield}). The radiative dynamo effect is then additive such that 
 \begin{equation}
 h_{ind}(T) = \frac{4\lambda}{\hbar\omega}\sum_{i=1}^N C_i = \frac{4\lambda}{\hbar\omega}C_{tot}.
\end{equation} 
In this formula, we measure each topological invariant locally on each spin through a similar formula as in Eq. (\ref{toponumber}) \cite{KarynReview}. Each spin is coupled in the same way to the microwave cavity. Here, we show an illustration on the topological two-spins model \cite{HH} when including an Ising interaction $r_z=r$ between spins along $z$ axis. The topological phase diagram admits different phases with $C_{tot}=2,1,0$ which are accessible  experimentally \cite{google}. The region $C_{tot}=1$ can also reveal different physics. When $M_1\neq M_2$ then either $C_1=0$, $C_2=1$ or vice-versa such that the spin-eigenstates at the poles correspond to polarizations along $\uparrow$ or $\downarrow$ direction dependently on the phase \cite{HH}. When $M_1=M_2=M$ then through the formation of a Bell state at south pole associated to the triplet state with $\sigma_1^z+\sigma_2^z=0$ this leads to a fractional topological phase with individual invariants $C_1=C_2=\frac{1}{2}$ \cite{HH,KarynReview}. In Fig. \ref{figure3}, then we verify that in the presence of an Ising interaction $r_z\sigma_z^1 \sigma_z^2$ the total dynamo response reveals the different topological phases in the adiabatic limit and weak-coupling. In general, we do see back-action effects of the cavity, such as a renormalization of the static interaction as 
\begin{equation}
r_{eff}=r_z - \frac{2\lambda^2}{\hbar\omega}, 
\end{equation}
which is measurable through the positions of the phase transitions; this can be revealed through the shift $a\rightarrow a+\frac{\lambda}{\hbar\omega}(\sigma_z^1+\sigma_z^2)$ at weak-coupling when completing the square. The fractional phase then occurs when $d-M<r_{eff}<d+M$. The fractional number of each spin can be measured individually when coupling one spin to the cavity only. Since increasing $\lambda$ would alter the transverse components of the magnetic field through Eq. (\ref{rotatedH}),  this progressively hinders the topological fractional phase i.e. the triplet state around one pole. We emphasize here that the topological spin array with $N$ spins develop an interesting series of fractions for the topological invariant for periodic boundary conditions \cite{HH,KarynReview}.
 
We develop the analysis on increasing the light-matter coupling through the cavity-frequency softening effect in particular for $r=0$ (related to Fig. \ref{figure3}); for the sake of clarity see Supplementary Material \cite{SM}. This leads to an interesting mathematical and numerical analysis on dynamical properties of the cavity potential profile and on the radiative dynamo response associated to Figs. \ref{figure2}  and \ref{figure3}. We compare our results with the situation of large $N$ through the Holstein-Primakoff transformation of the spin-wave theory and quantum optics which gives rise to an instability when $\lambda_c = \sqrt{\frac{d\hbar\omega\sin\theta}{2N}}$ \cite{SM}.
For one spin, $\lambda_c$ corresponds to the coupling at which the cavity potential develops two minimas with $\pm h_{ind}=\pm x$ \cite{SM}. 

Then, we will describe how the methodology can be applied to a topological material described through a Haldane model on the honeycomb lattice \cite{Haldanehoneycomb}. The spin then corresponds to a pseudo-spin describing the relative occupancy of particles (electrons) on the two sublattices $A$ and $B$ of the honeycomb lattice. We assume that the coupling with the cavity occurs preferably around ${\bf r}={\bf 0}$ on the lattice similarly as in Ref. \cite{JulianKaryn}. The ground-state wavefunction in the model can be generally written in the form $|\Psi\rangle = \prod_{{\bf k}\in BZ}(\alpha({\bf k}) c^{\dagger}_{{\bf k},A} + \beta({\bf k}) c^{\dagger}_{{\bf k},B})|0\rangle$ with the functions $\alpha({\bf k})$ and $\beta({\bf k})$ that will depend on the detail of the topological band structure (and those functions must be differenciated from the functions $\alpha$ and $\beta$ introduced above). The coupling with the cavity which is supposed to be a capacitive coupling is then also (quite) ``local'' in the wave-vector space as a result of the form of the ground-state wavefunction i.e. terms such as $c^{\dagger}_{{\bf k},A} c_{{\bf k}',A}$ simplify to zero (in average). We implicitly assume that one sublattice couples more prominently to the cavity as a result of the potential asymmetry
induced from the $M$ term. We implicitly assume that $n_A+n_B=1$ such that we are at half-filling. Since the coupling with the cavity is assumed to be vertical there is no coupling with the in-plane current. Therefore, the Hamiltonian reads
\begin{eqnarray}
H &=& \sum_{\bf k} \psi^{\dagger}_{\bf k} \left(-{\bf d}_{\bf k}\cdot \mathbfit{\sigma}\right)\psi_{\bf k} + \hbar\omega a^{\dagger} a \\ \nonumber
&+& \lambda\sum_{{\bf k}} (n_A({\bf k}) - n_B({\bf k}))(a+a^{\dagger}).
\end{eqnarray}
We introduce the spinor representation $\psi^{\dagger}_{\bf k} = (c_{{\bf k},A}^{\dagger}, c_{{\bf k},B}^{\dagger})$ and for a sublattice $i=(A,B)$ $n_i({\bf k}) = c^{\dagger}_{{\bf k},i} c_{{\bf k},i}$. Within these definitions, from dimensional aspect 
$\lambda$ scales as $\sim 1/N$ i.e. the number of sites on one sublattice. The ${\bf d}({\bf k})=(d_x({\bf k}),d_y({\bf k}),d_z({\bf k}))$ vector represents the tight-binding model and the effect of the modulated potential on the lattice
i.e. the $M$ term is hidden in $d_{z}({\bf k})$ \cite{Haldane,KarynAndrea}. The Haldane model is realized e.g. in graphene through Floquet mechanism \cite{Cavalleri}.
The coupling with the cavity can be written in terms of the pseudo-spin as $\lambda\sum_{{\bf k}}\psi^{\dagger}_{\bf k} \sigma_z \psi_{\bf k}$ if the (local) coupling with one sublattice of the lattice is more efficient. 

To visualise the relation with the spin-$\frac{1}{2}$ model on the Bloch sphere, it is useful then to place the two inequivalent Dirac points $K$ and $K'$ within the Brillouin zone at the two poles i.e. at $\theta=0$ and $\theta=\pi$. The hopping terms in the Haldane model then produce indeed the equivalent of a radial magnetic field acting on the pseudo-spin. The method is introduced in Ref. \cite{KarynAndrea} with a description of the microscopic parameters such that close to the Dirac points $d_z=\zeta m +M$. The term $\zeta m$ provides the topological origin as a result of mass inversion at the two Dirac points where $\zeta=\pm 1$ at $K$ and $K'$ respectively. The topological phase transition then occurs when $d_z=0$.

From the Heisenberg equations of motion, generalizing Eq. (\ref{topofield}) at equilibrium $\langle \sigma_z(k_x,k_y,T)\rangle=\langle \sigma_z(k_x,k_y)\rangle$ 
\begin{equation}
h_{ind}(T) = -\frac{2\lambda}{\hbar\omega}\sum_{k_x,k_y} \langle \sigma_z(k_x,k_y)\rangle(1-\cos(\omega T)).
\end{equation}
We introduce the general definition $\langle \sigma_z({\bf k})\rangle=\langle n_A({\bf k})\rangle - \langle n_B({\bf k})\rangle=|\alpha({\bf k})|^2 - |\beta({\bf k})|^2$. Interestingly, $\sum_{k_x,k_y}\langle \sigma_z(k_x,k_y)\rangle$ is related to the total spin response of the monopole on the unit sphere \cite{KarynAndrea} which then provides a topological response via $M$ quite similar to orbital magnetism \cite{BiancoResta,Sariah} but in the pseudo-spin sector on the lattice. Indeed, within the topological phase $\frac{1}{N}\sum_{k_x,k_y}\langle \sigma_z(k_x,k_y)\rangle \sim \frac{1}{\pi}\kappa$ where $\kappa=\frac{2}{3}\frac{M}{B}C$ and with our notations above we have $B=|{\bf d}|$ with $C$ the topological invariant \cite{KarynAndrea}. The derivative of $\kappa$ with $M$ is then fixed within the topological phase and is proportional to $C$. At the topological phase transition, we also find a decay in this derivative. Then, we will fix $\omega T=2n\pi$ such that the equilibrium response is zero and we address the effect of an electric field parallel to $y$ axis in correspondence to the driving effect $\theta(t)=vt$. Then, we map the Brillouin zone $\{k_x,k_y\}$ with the same definitions as in Ref. \cite{KarynAndrea} i.e. the polar angle $\theta$ corresponds to $k_y$ and $k_x$ is then associated to the orthogonal direction i.e. with $\varphi$ on the unit sphere. In this way, the quantum Hall conductivity in the plane - when integrating the current density on all the wave-vectors in momentum space - is equivalent to the transversal quantum Hall current $|J_{\varphi}|$ addressed above within the gravitational response on the sphere or on the associated cylinder \cite{KarynReview}.  Therefore, when we apply the electric field along $y$ this is equivalent in the semi-classical way as $k_y(t) = \frac{eE}{\hbar}t=vt=\theta(t)$, such that $\sum_{k_y}\langle \sigma_z(k_y,t)\rangle \delta(k_y(t)-vt) =\langle \sigma_z(t)\rangle$. Within the adiabatic limit $v\rightarrow 0$, the `dynamo' field reads
\begin{equation}
\delta h_{ind}(T) = -\frac{2\tilde{\lambda}}{\hbar\omega}\left(\langle \sigma_z(T)\rangle - \langle\sigma_z(0)\rangle \right).
\end{equation}
Here, $\tilde{\lambda}$ includes the implicit summation on $k_x$. Again, we assume that the time difference $T$ is sufficiently long such that the response will also include all $k_y$ points along the way such that $k_y\in [K_y;K'_y]$ corresponding to $\theta\in [0;\pi]$. Close to the Dirac points, similar to the spin-$\frac{1}{2}$, $|\alpha({\bf k})|^2 - |\beta({\bf k})|^2=\hbox{sgn}(\zeta m+M)$. 
Then, $h_{ind}(T)$ measures the same information as the Karplus-Luttinger velocity associated to the quantum Hall response \cite{KarynReview}
\begin{eqnarray}
\delta h_{ind}(T) &=& -\frac{2\tilde{\lambda}}{\hbar\omega}\int_0^T dt \frac{\partial}{\partial t}\langle \sigma_z\rangle \\ \nonumber
&=& \frac{2\tilde{\lambda}}{\hbar\omega}\int_0^T dt \frac{e{\bf E}}{\hbar}\times {\bf R}(k_y(t)),
\end{eqnarray}
where ${\bf R}$ is the Berry curvature. Measuring at different times would allow to re-build the Berry curvature and the topological invariant.
Quantum fluctuations in the effective magnetic field also induce a topological response which is measurable through the cavity. 

To summarize, we have shown how topological properties of spins-$\frac{1}{2}$ and of topological materials are encoded in quantum fluctuations in a cavity initially at equilibrium. The induced radiative field provides a measure of the topological invariant
and of topological phase transitions through physical and realistic protocols. These thoughts then introduce a correspondence with the response to classical light \cite{global,Nathan,Hamburg,C2NStokes} and with orbital magnetism \cite{BiancoResta,Sariah}.
Similar quantum fluctuations may be introduced in the curved space-time linked to stochastic theories. This work may also find applications in energy through quantum heat and through the topologically protected transport. 

Han Zhao thanks the PhD Track program and CPHT at Ecole Polytechnique for the kind support. We acknowledge discussions with Yann Daniel and Matteo Moessner.

\section{Cavity-Frequency Softening Effect and Induced Interaction}

Here, we formulate a self-consistent approach for the cavity dynamics. Also, we introduce the precise potential in the cavity as a function of $\lambda$ for two spins.

We begin with the driven two-spins Hamiltonian
\begin{equation}
\begin{aligned}
H(t)
={}&
-d\sin\theta\,S_x
-(d\cos\theta+M)S_z
+r\sigma_z^{1}\sigma_z^{2}
\\
&+\hbar\omega a^\dagger a
+\lambda S_z(a+a^\dagger),
\end{aligned}
\label{eq:H}
\end{equation}
where
\begin{equation}
S_\alpha=\sigma_\alpha^{1}
+\sigma_\alpha^{2},
\qquad
\theta=vt,
\qquad
T=\frac{\pi}{v}.
\end{equation}
We introduce the cavity response as
\begin{equation}
\label{eq:D}
\mathcal D(T)=
\frac{\hbar\omega}{4\lambda}x(T)=\frac{\hbar\omega}{4\lambda}\langle a+a^\dagger\rangle.
\end{equation}

We first fix $r=0$ and the goal of this Section is to understand the difference between a self-coherent description response and the  effective induced-interaction approach with $r_{eff}=r-\frac{2\lambda^2}{\hbar\omega}$
which is obtained when completing the square in the cavity Hamiltonian. The instantaneous spin Hamiltonian is
\begin{equation}
\label{eq:Sz}
H_{\mathrm{spin}}
=
-d\sin\theta\,S_x
-
[d\cos\theta+M-\lambda x(t)]S_z.
\end{equation}
Its instantaneous ground-state polarization is
\begin{equation}
\langle S_z\rangle
=
\frac{2[d\cos\theta+M-\lambda x]}{\sqrt{
d^2\sin^2\theta+[d\cos\theta+M-\lambda x]^2}}.
\end{equation}
The cavity equations of motion are
\begin{equation}
\dot x=\omega p,
\qquad
\dot p=-\omega x
-\frac{2\lambda}{\hbar}\langle S_z\rangle.
\end{equation}
Therefore,
\begin{equation}
\label{eq:cavity}
\ddot x+\omega^2x
=
-\frac{2\omega\lambda}{\hbar}
\langle S_z\rangle.
\end{equation}
Together with Eq.~\eqref{eq:Sz}, this gives
the full nonlinear self-consistent dynamics
within the instantaneous ground-state approximation.
We fix the initial conditions
\begin{equation}
x(0)=\dot x(0)=0.
\end{equation}

{\color{blue} Linearization and Frequency Renormalization.---} To first order in the cavity-induced field $\lambda x$,
\begin{equation}
\label{eq:linearSz}
\langle S_z\rangle
\simeq
S_z^{(0)}(\theta)
- \lambda\chi(\theta)x,
\end{equation}
where
\begin{equation}
S_z^{(0)}(\theta)
= \frac{
2(d\cos\theta+M)
}{\sqrt{
d^2\sin^2\theta+
(d\cos\theta+M)^2
}
},
\end{equation}
and
\begin{equation}
\label{eq:chi}
\chi(\theta)
=
\frac{
2d^2\sin^2\theta
}{
\left[
d^2\sin^2\theta+
(d\cos\theta+M)^2
\right]^{3/2}
}.
\end{equation}
Substituting Eq.~\eqref{eq:linearSz}
into Eq.~\eqref{eq:cavity}, we obtain
\begin{equation}
\label{eq:linear}
\ddot x_{\mathrm{lin}}
+
\Omega_{\mathrm{cav}}^2(\theta)x_{\mathrm{lin}}
=
-\frac{2\omega\lambda}{\hbar}
S_z^{(0)}(\theta),
\end{equation}
with the renormalized cavity frequency effect 
\begin{equation}
\label{eq:Omega}
\Omega_{\mathrm{cav}}^2(\theta)
=
\omega^2
- \frac{2\omega\lambda^2}{\hbar}
\chi(\theta).
\end{equation}
Explicitly,
\begin{equation}
\Omega_{\mathrm{cav}}^2(\theta)
=
\omega^2
-
\frac{
4\omega\lambda^2d^2\sin^2\theta
}{
\hbar
\left[
d^2\sin^2\theta+
(d\cos\theta+M)^2
\right]^{3/2}
}.
\end{equation}
The negative frequency correction describes
the softening of the linearized cavity mode
induced by the longitudinal spin susceptibility.
Importantly, Eq.~\eqref{eq:linear} retains
repeated linear cavity feedback because
the equation is solved without truncating
its solution at a fixed order in $\lambda$.
However, the approximation assumes that
the cavity-induced longitudinal field
remains sufficiently small for the
expansion of the spin polarization to
be accurate.

{\color{blue} Analytical Solution for the Dynamo Response through the Green's Function.---} 
We define
\begin{equation}
\label{eq:DeltaD}
\Delta\mathcal D(T)
=
\mathcal D_{\mathrm{SC}}(T)
-
\mathcal D_{\mathrm{eff}}(T),
\end{equation}
where $\mathcal D_{\mathrm{SC}}$ is the full
nonlinear self-consistent response and
$\mathcal D_{\mathrm{eff}}$ is the static effective-interaction reference.
We first derive the corresponding difference
within the linearized approximation,
\begin{equation}
\Delta\mathcal D_{\mathrm{lin}}(T)
=
\mathcal D_{\mathrm{lin}}(T)
-
\mathcal D_{\mathrm{eff}}(T).
\end{equation}
The retarded Green's function of the
unperturbed cavity oscillator is
\begin{equation}
G_0(t,t')
=
\frac{\sin[\omega(t-t')]}{\omega}
\Theta(t-t').
\end{equation}
Rewriting Eq.~\eqref{eq:linear} as
\begin{equation}
\begin{aligned}
\ddot x_{\mathrm{lin}}+\omega^2x_{\mathrm{lin}}
={}&
-\frac{2\omega\lambda}{\hbar}S_z^{(0)}
\\
&+
\frac{2\omega\lambda^2}{\hbar}
\chi x_{\mathrm{lin}},
\end{aligned}
\end{equation}
we obtain
\begin{equation}
\begin{aligned}
\label{eq:xintegral}
x_{\mathrm{lin}}(T)
={}&
-\frac{2\lambda}{\hbar}
\int_0^T
\sin[\omega(T-t)]S_z^{(0)}(t)\,dt
\\
&+
\frac{2\lambda^2}{\hbar}
\int_0^T
\sin[\omega(T-t)]
\chi(t)x_{\mathrm{lin}}(t)\,dt.
\end{aligned}
\end{equation}

The corresponding dynamo response is
\begin{equation}
\begin{aligned}
\label{eq:Dlin}
\mathcal D_{\mathrm{lin}}(T)
={}&
-\frac{\omega}{2}
\int_0^T
\sin[\omega(T-t)]S_z^{(0)}(t)\,dt
\\
&+
\frac{\omega\lambda}{2}
\int_0^T
\sin[\omega(T-t)]
\chi(t)x_{\mathrm{lin}}(t)\,dt.
\end{aligned}
\end{equation}

{\color{blue} Static Effective Interaction Reference and Dynamo Response Difference.---} 
We introduce
\begin{equation}
S_z^{\mathrm{eff}}(t)
=
\langle S_z\rangle_{\mathrm{GS}}
\left(
\theta=vt,r_{\mathrm{eff}}
\right)
\end{equation}
as the instantaneous ground-state polarization of the effective spin Hamiltonian,
evaluated without dynamical cavity feedback. The corresponding response is
\begin{equation}
\label{eq:Deff}
\mathcal D_{\mathrm{eff}}(T)
=
-\frac{\omega}{2}
\int_0^T
\sin[\omega(T-t)]
S_z^{\mathrm{eff}}(t)\,dt.
\end{equation}

{\color{blue} Formula for $\mathcal D(T)$.---}
Subtracting Eq.~\eqref{eq:Deff}
from Eq.~\eqref{eq:Dlin} gives
\begin{equation}
\label{eq:DeltaDlin}
\begin{aligned}
\Delta\mathcal D_{\mathrm{lin}}(T)
={}&
\frac{\omega}{2}
\int_0^T
\sin[\omega(T-t)]
\left[
S_z^{\mathrm{eff}}(t)-S_z^{(0)}(t)
\right]dt
\\[6pt]
&+
\frac{\omega\lambda}{2}
\int_0^T
\sin[\omega(T-t)]
\chi(t)x_{\mathrm{lin}}(t)\,dt.
\end{aligned}
\end{equation}
This results in
\begin{equation}
\Delta\mathcal D_{\mathrm{lin}}
=
\Delta\mathcal D_{\mathrm{static}}
+
\Delta\mathcal D_{\mathrm{back}},
\end{equation}
where the first term describes the static
effective-interaction correction and the
second term describes dynamical cavity back-action.

From Eq.~\eqref{eq:Omega},
\begin{equation}
\omega^2-\Omega_{\mathrm{cav}}^2(t)
=
\frac{2\omega\lambda^2}{\hbar}\chi(t),
\end{equation}
we can express the final result directly in terms of the cavity frequency renormalization:

\begin{equation}
\label{eq:DeltaDfinal}
\begin{aligned}
\Delta\mathcal D_{\mathrm{lin}}(T)
={}&
\frac{\omega}{2}
\int_0^T
\sin[\omega(T-t)]
\left[
S_z^{\mathrm{eff}}(t)-S_z^{(0)}(t)
\right]dt
\\[6pt]
+&
\frac{\hbar}{4\lambda}
\int_0^T
\sin[\omega(T-t)]
\left[
\omega^2-\Omega_{\mathrm{cav}}^2(t)
\right]
x_{\mathrm{lin}}(t)\,dt.
\end{aligned}
\end{equation}
Equation~\eqref{eq:DeltaDfinal} directly connects
the static effective interaction, cavity
frequency renormalization, and the final
dynamo response difference.

The full nonlinear difference satisfies
\begin{equation}
\label{eq:nonlinearcorrection}
\Delta\mathcal D(T)
=
\Delta\mathcal D_{\mathrm{lin}}(T)
+
\frac{\hbar\omega}{4\lambda}
\left[
x_{\mathrm{SC}}(T)-x_{\mathrm{lin}}(T)
\right].
\end{equation}
Thus, Eq.~\eqref{eq:DeltaDfinal} provides
a linearized approximation rather than
an exact closed-form solution for the
full nonlinear response.

{\color{blue} Numerical Results and Discussion.---}
For the two-spin dynamical calculations,
we fix the parameters $d=1$, $M=0.5$, $\omega=1$, $v=0.1$, $\hbar=1$, $r=0$ and $T=10\pi$. We provide a comparison of the different methods related to Fig. 3 in the Letter. The numerical results are
\begin{center}
\begin{tabular}{| l | c |}
\hline
Model & $\mathcal D(T)$ \\
\hline
Original reference & 2.05349 \\
Static effective interaction & 2.04848 \\
Linearized self-consistent & 1.98051 \\
Full nonlinear self-consistent & 1.98573 \\
\hline
\end{tabular}
\end{center}
The Original reference does not include the effect of the cavity back-action.
The linearized model reproduces the final
nonlinear response with a relative deviation
\begin{equation}
\frac{
|\mathcal D_{\mathrm{lin}}
-\mathcal D_{\mathrm{SC}}|
}{
|\mathcal D_{\mathrm{SC}}|
}
\times100\%
\approx0.26\%.
\end{equation}
The response difference can be decomposed as
\begin{equation}
\begin{aligned}
\Delta\mathcal D_{\mathrm{static}}
&\approx+0.00501,\\
\Delta\mathcal D_{\mathrm{back}}
&\approx-0.07298.
\end{aligned}
\end{equation}
Therefore,
\begin{equation}
\Delta\mathcal D_{\mathrm{lin}}
\approx-0.06797,
\qquad
\Delta\mathcal D
\approx-0.06275.
\end{equation}
The dynamical back-action contribution is therefore substantially larger than the static
effective-interaction correction.

{\color{blue} Validity of the Linearized Approximation.---} 
The accuracy of the linearized description depends on the coupling strength. Below, we provide a comparison between nonlinear and linearized
two-spin dynamical responses at $T=10\pi$.

\begin{center}
\label{tab:two_spin_validity}
\begin{tabular}{|c|ccc|}
\hline
$\lambda$
&
$\mathcal D_{\mathrm{SC}}$
&
$\mathcal D_{\mathrm{lin}}$
&
Relative error \\
\hline
0.01 & 2.053379 & 2.053378 & $<0.001\%$ \\
0.02 & 2.052970 & 2.052968 & $<0.001\%$ \\
0.05 & 2.047081 & 2.046963 & $0.0058\%$ \\
0.10 & 1.985734 & 1.980513 & $0.263\%$ \\
0.125 & 1.903764 & 1.885308 & $0.970\%$ \\
0.15 & 1.770799 & 1.719839 & $2.88\%$ \\
0.20 & 1.333472 & 1.114110 & $16.45\%$ \\
0.30 & 0.171459 & -0.112137 & -- \\
\hline
\end{tabular}
\end{center}
The approximation remains accurate
at $\lambda=0.1$, but the deviation
increases at stronger coupling, where nonlinear corrections to
the spin polarization become important. These errors characterize the final dynamo response, rather than the accuracy of the entire cavity trajectory.

{\color{blue} General Method with interactions $r\neq 0$.---} For $r\neq0$, we define the longitudinal
susceptibility of the interacting two-spin ground state,
\begin{equation}
\chi(\theta,r)=
\left.
\frac{\partial\langle S_z\rangle}
{\partial B_z}
\right|_{B_z=d\cos\theta+M}.
\end{equation}
The linearized cavity equation becomes
\begin{equation}
\ddot x_{\mathrm{lin}}
+
\Omega_{\mathrm{cav}}^2(\theta,r)x_{\mathrm{lin}}
=
-\frac{2\omega\lambda}{\hbar}
S_z^{(0)}(\theta,r),
\end{equation}
where
\begin{equation}
\Omega_{\mathrm{cav}}^2(\theta,r)
=
\omega^2
-
\frac{2\omega\lambda^2}{\hbar}
\chi(\theta,r).
\end{equation}
This provides a route to generalize (extend)
the analysis of $\Delta\mathcal D(T)$ in the presence of spin-spin interaction.
The interacting susceptibility may be calculated numerically
from the ground state of the two-spin Hamiltonian.

\section{One Spin Model: Linear and Nonlinear Cavity Potential, Cavity Frequency}

Here, we address the one-spin situation as in the article and the quest is to give further results associated to Fig. 2 in the article and on the behavior of $h_{ind}(\theta)$. For simplicity, we introduce $d=1$, $M=0.5$, $\omega=1$ and $\hbar=1$. The characteristic angle is
\begin{equation}
\theta_*=
\arccos\left(-\frac{M}{d}\right)
=
\frac{2\pi}{3}.
\end{equation}
the longitudinal
susceptibility is
\begin{equation}
\chi^{(1)}(\theta)
=
\frac{
d^2\sin^2\theta
}{
\left[
d^2\sin^2\theta+
(d\cos\theta+M)^2
\right]^{3/2}
}.
\end{equation}
The linearized cavity frequency becomes
\begin{equation}
\label{eq:Omega_single}
\Omega_{\mathrm{lin}}^2(\theta)
=
\omega^2-
\frac{2\omega\lambda^2}{\hbar}
\chi^{(1)}(\theta).
\end{equation}
The susceptibility differs by a factor
of two from the two-spins susceptibility. For the parameters considered,
\begin{equation}
\Omega_{\mathrm{lin}}^2(\theta)
=
1-
2\lambda^2
\frac{\sin^2\theta}{
[\sin^2\theta+(\cos\theta+0.5)^2]^{3/2}
}.
\end{equation}
At $\theta=\theta_*$,
\begin{equation}
\label{eq:Omega_star}
\Omega_{\mathrm{lin}}^2(\theta_*)
=
1-\frac{4\lambda^2}{\sqrt{3}}.
\end{equation}
The linearized approximation becomes `critical' when
\begin{equation}
\Omega_{\mathrm{lin}}^2(\theta_*)=0.
\end{equation}
This defines the (critical) coupling
\begin{equation}
\label{eq:lambdac}
\lambda_c
=
\sqrt{\frac{\sqrt{3}}{4}}
\approx0.658.
\end{equation}

In the Table below, then we address three coupling strengths associated to the strong-coupling limit $\lambda=0.5, 1, 2$ associated to Fig. 2 in the article. 
\\
\\
{\it Comparison of the linearized frequency,
the stable self-consistent local frequency,
and the dynamo response for the single-spin model at
$\theta_*=2\pi/3$. All frequencies are squared.}

\begin{center}
\begin{tabular}{cccc}
\hline
$\lambda$
&
$\Omega_{\mathrm{lin}}^2$
&
$\Omega_{\mathrm{SC}}^2$
&
$|x_{\mathrm{SC}}|$
\\
\hline
0.5 & 0.423 & 0.423 & 0 \\
1.0 & -1.309 & 0.8125 & 1.803 \\
2.0 & -8.238 & 0.9883 & 3.976 \\
\hline
\end{tabular}
\end{center}

Here $\Omega_{\mathrm{SC}}^2$ denotes
the local frequency squared around
a stable nonlinear self-consistent
equilibrium position. The analytical expressions for
$\Omega_{\mathrm{SC}}^2$ and
$x_{\mathrm{SC}}$ are derived below. For $\lambda=0.5$, the symmetric
solution with $x=0$ remains
locally stable at $\theta_*$. For $\lambda=1$ and $\lambda=2$,
the negative value of $\Omega_{\mathrm{lin}}^2$ indicates
an instability of the symmetric mean-field stationary point. It does not indicate an instability
of the full quantum Hamiltonian. Instead, nonlinear self-consistency
produces two stable `displaced' branches at $\pm x_{\mathrm{SC}}$.

{\color{blue} Mode Softening.---} We first recall the frequency
renormalization in the two-spins dynamical model. For the parameters considered,
\begin{equation}
\Omega_{\mathrm{cav}}^2(\theta)
=
1-
4\lambda^2
\frac{\sin^2\theta}{
[\sin^2\theta+(\cos\theta+0.5)^2]^{3/2}}.
\end{equation}
At $\lambda=0.1$, the effective
frequency squared remains positive
throughout the driving interval. Therefore, the observed response difference
does not require a negative instantaneous
frequency squared. Instead, the time-dependent frequency
renormalization modifies the amplitude
and phase of the cavity motion.

We now analyze the corresponding
single-spin equilibrium problem
at stronger coupling.

{\color{blue} Nonlinear Self-Consistent Cavity Potential at Strong Coupling.---}
We define \begin{equation}
A(\theta)=d\sin\theta,
\qquad
B(\theta)=d\cos\theta+M.
\end{equation}
The adiabatic effective cavity potential is
\begin{equation}
\label{eq:Veff}
V_{\mathrm{eff}}(x,\theta)
=
\frac{\hbar\omega}{4}x^2
-
\sqrt{
A^2(\theta)+
[B(\theta)-\lambda x]^2
}.
\end{equation}
This potential is obtained by minimizing
the spin energy at fixed $x$ and $\theta$.
The equilibrium satisfies
\begin{equation}
\frac{\partial V_{\mathrm{eff}}}
{\partial x}=0.
\end{equation}
Explicitly,
\begin{equation}
\label{eq:selfconsistent}
\frac{\hbar\omega}{2}x
+
\lambda
\frac{B-\lambda x}
{\sqrt{A^2+(B-\lambda x)^2}}
=0.
\end{equation}
The effective frequency squared
around a self-consistent stationary
position is determined by the local
curvature of the potential,
\begin{equation}
\Omega_{\mathrm{SC}}^2
=
\frac{2\omega}{\hbar}
\left.
\frac{\partial^2V_{\mathrm{eff}}}
{\partial x^2}
\right|_{x=x_{\mathrm{SC}}}.
\end{equation}
Therefore, \begin{equation}
\label{eq:OmegaSC}
\Omega_{\mathrm{SC}}^2(\theta)
=
\omega^2-
\frac{
2\omega\lambda^2A^2
}{
\hbar
[A^2+(B-\lambda x_{\mathrm{SC}})^2]^{3/2}
}.
\end{equation}
The linearized expression is developed around $x=0$ whereas Eq.~\eqref{eq:OmegaSC}
is evaluated around a stationary solution of the full nonlinear self-consistency equation.

{\color{blue} Analytical Solution at the Characteristic Angle.---}
At $\theta=\theta_*$, $B(\theta_*)=0$.
Defining
\begin{equation}
A_*=d\sin\theta_*,
\end{equation}
the effective potential becomes
\begin{equation}
\label{eq:Vstar}
V_{\mathrm{eff}}(x,\theta_*)
=
\frac{\hbar\omega}{4}x^2
-
\sqrt{A_*^2+\lambda^2x^2}.
\end{equation}
This potential is symmetric under
\begin{equation}
x\rightarrow-x.
\end{equation}
Its stationary points satisfy
\begin{equation}
x
\left[
\frac{\hbar\omega}{2}
-
\frac{\lambda^2}
{\sqrt{A_*^2+\lambda^2x^2}}
\right]
=0.
\end{equation}
The symmetric solution
\begin{equation}
x=0
\end{equation}
always exists.
Its local stability is determined by
\begin{equation}
\Omega_{\mathrm{lin}}^2(\theta_*)
=
\omega^2-
\frac{2\omega\lambda^2}
{\hbar A_*}.
\end{equation}
The critical coupling is therefore
\begin{equation}
\label{mode}
\lambda_c^2
=
\frac{\hbar\omega A_*}{2}.
\end{equation}
For $\lambda<\lambda_c$, the stable equilibrium is $x_{\mathrm{SC}}=0$.
For $\lambda>\lambda_c$, two additional stationary solutions appear,
\begin{equation}
x_{\mathrm{SC}}^\pm
=
\pm
\frac{2\lambda}{\hbar\omega}
\sqrt{
1-
\left(
\frac{\lambda_c}{\lambda}
\right)^4
}.
\label{eq:xbranches}
\end{equation}
These two solutions correspond
to degenerate minima of the
effective potential. The symmetric solution becomes
a local maximum. Substituting Eq.~\eqref{eq:xbranches}
into Eq.~\eqref{eq:OmegaSC},
we obtain
\begin{equation}
\label{eq:OmegaSCstar}
\Omega_{\mathrm{SC}}^2(\theta_*)
=
\omega^2
\left[
1-
\left(
\frac{\lambda_c}{\lambda}
\right)^4
\right],
\qquad
\lambda>\lambda_c.
\end{equation}
For $\lambda<\lambda_c$,
the stable solution is $x=0$ and
\begin{equation}
\Omega_{\mathrm{SC}}^2(\theta_*)
=
\omega^2
\left[
1-
\left(
\frac{\lambda}{\lambda_c}
\right)^2
\right].
\end{equation}
Both expressions approach zero
at the mean-field critical coupling.

Above the critical coupling,
the local frequency becomes positive
again around the displaced minima.

In the strong-coupling limit,
\begin{equation}
\lim_{\lambda\rightarrow\infty}
\Omega_{\mathrm{SC}}^2(\theta_*)
= \omega^2.
\end{equation}
Thus, the recovery of the local
cavity frequency does not imply
weak spin-cavity coupling.

Rather, it reflects the reduced
longitudinal spin susceptibility
around strongly displaced
equilibrium configurations.

\section{Many-Body quantum dynamo effect through Holstein-Primakoff transformation}

Here, we study the situation with $N$ spins and we will address the theory from the Holstein-Primakoff transformation.
We start from the many-body Hamiltonian
\begin{eqnarray}
H &=&
-d\sum_{\ell=1}^{N}
\left(
\sin\theta\,\sigma_x^\ell+
\cos\theta\,\sigma_z^\ell
\right) \\ \nonumber
&+&\hbar\omega a^\dagger a 
+\lambda(a+a^\dagger)
\sum_{\ell=1}^{N}\sigma_z^\ell
-M\sum_{\ell=1}^{N}\sigma_z^\ell.
\end{eqnarray}
We introduce the collective operators
\begin{equation}
S^x=\sum_{\ell=1}^{N}\sigma_x^\ell,
\qquad
S^z=\sum_{\ell=1}^{N}\sigma_z^\ell.
\end{equation}
The Hamiltonian can then be written as
\begin{eqnarray}
H &=&
-d\sin\theta\,S^x
+\hbar\omega a^\dagger a \\ \nonumber
&+&
\left[
-d\cos\theta-M+\lambda(a+a^\dagger)
\right]S^z.
\end{eqnarray}
We have fixed the azimuthal angle $\varphi=0$.
We consider fluctuations around a state polarized along the
positive $x$ direction. In this representation, the
Holstein--Primakoff expansion reads
\begin{align}
S^x &= N-2b^\dagger b,\\
S^z &\simeq \sqrt{N}\,(b+b^\dagger),
\end{align}
where terms of higher order in $1/\sqrt{N}$ are neglected. 


In this way, we obtain
\begin{eqnarray}
H_{\mathrm{HP}}
&=& 2d\sin\theta\,b^\dagger b
+\hbar\omega a^\dagger a \\ \nonumber 
&-&\sqrt{N}(d\cos\theta+M)(b+b^\dagger)
+\lambda\sqrt{N}
(a+a^\dagger)(b+b^\dagger),
\end{eqnarray}
plus an additional term $-dN\sin\theta$.
For the sake of clarity, we introduce
\begin{align}
\Omega_b(\theta) &\equiv 2d\sin\theta,\\ 
F(\theta,M) &\equiv \sqrt{N}(d\cos\theta+M),\\
g_N &\equiv \sqrt{N}\lambda.
\end{align}
The constant $\hbar$ is absorbed into the redefinition of $\Omega_b$.
The quadratic Hamiltonian therefore takes the compact form
\begin{equation}
H_{\mathrm{HP}}=
\hbar\omega a^\dagger a
+\Omega_b b^\dagger b
-F(b+b^\dagger)
+g_N(a+a^\dagger)(b+b^\dagger).
\end{equation}

At $\theta=\pi/2$ and $M=0$, one has
\begin{equation}
\Omega_b=2d,
\qquad
F=0,
\end{equation}
and the Hamiltonian reduces to
\begin{equation}
H_{\mathrm{HP}}
=
\hbar\omega a^\dagger a
+2d\,b^\dagger b
+\sqrt{N}\lambda
(a+a^\dagger)(b+b^\dagger).
\end{equation}

For general values of $\theta$ and $M$, the Hamiltonian reveals a
term linear in the spin-wave mode $b$. Therefore, the point
$\langle b\rangle=0$ is in general not the equilibrium configuration. Therefore, we introduce the possibility of real physical shifts (displacements) in the $a$ and $b$ operators (that generally account for situations where the ground state
is distinct from the vacuum)
\begin{equation}
a=c+\alpha,
\qquad
b=\eta+\beta,
\end{equation}
with
\begin{align}
a+a^\dagger
&=
c+c^\dagger+2\alpha,\\
b+b^\dagger
&=
\eta+\eta^\dagger+2\beta.
\end{align}
Here, $c$, $c^{\dagger}$, $\eta$, $\eta^{\dagger}$ are bosonic operators and $(\alpha,\beta)\in\mathcal{R}$.
The corresponding mean-field energy is
\begin{equation}
E_{\mathrm{MF}}(\alpha,\beta)
=
\hbar\omega\alpha^2
+\Omega_b\beta^2
-2F\beta
+4g_N\alpha\beta.
\end{equation}

The stationary configuration is determined by
\begin{equation}
\frac{\partial E_{\mathrm{MF}}}{\partial\alpha}=0,
\qquad
\frac{\partial E_{\mathrm{MF}}}{\partial\beta}=0.
\end{equation}
The first equation gives
\begin{equation}
2\hbar\omega\alpha+4g_N\beta=0,
\end{equation}
and therefore
\begin{equation}
\alpha=-\frac{2g_N}{\hbar\omega}\beta.
\end{equation}
The second equation gives
\begin{equation}
2\Omega_b\beta-2F+4g_N\alpha=0,
\end{equation}
or
\begin{equation}
\Omega_b\beta+2g_N\alpha=F.
\end{equation}

Using the expression for $\alpha$, we obtain
\begin{equation}
\left(
\Omega_b-\frac{4g_N^2}{\hbar\omega}
\right)\beta
=
F.
\end{equation}
Hence,
\begin{equation}
\beta
=
\frac{F}
{\Omega_b-\dfrac{4g_N^2}{\hbar\omega}}.
\end{equation}
The cavity shift is accordingly
\begin{equation}
\alpha
=
-\frac{2g_NF}
{\hbar\omega\Omega_b-4g_N^2}.
\end{equation}
In terms of the original parameters,
\begin{equation}
\beta
=
\frac{
\sqrt{N}(d\cos\theta+M)
}{
2d\sin\theta-\dfrac{4N\lambda^2}{\hbar\omega}
}.
\end{equation}

The solution becomes singular when
\begin{equation}
\Omega_b-\frac{4g_N^2}{\hbar\omega}=0,
\end{equation}
or equivalently when
\begin{equation}
4g_N^2=\hbar\omega\Omega_b.
\end{equation}
Thus, the instability occurs at the collective coupling
\begin{equation}
g_{N,c}=
\frac{1}{2}\sqrt{\hbar\omega\Omega_b}.
\end{equation}
Introducing
\begin{equation}
\Omega_b=2d\sin\theta,
\end{equation}
we obtain
\begin{equation}
g_{N,c}(\theta)=\sqrt{\frac{d\hbar\omega\sin\theta}{2}}.
\end{equation}
Since
\begin{equation}
g_N=\sqrt{N}\lambda,
\end{equation}
the corresponding microscopic coupling is
\begin{equation}
\lambda_c(\theta)
=\sqrt{
\frac{d\hbar\omega\sin\theta}{2N}
}.
\end{equation}
This approach then shows a radiation instability occurring around the equatorial plane when increasing $\lambda$. In the Section just above we show a relation with the situation of one spin
in our model at $\theta=\theta_*=\frac{2\pi}{3}$ leading to $\lambda_c\sim 0.658$, through the form of the induced potential profile in the cavity and Eq. (\ref{mode}). 

\end{document}